\documentclass[journal=nalefd,manuscript=letter,layout=twocolumn]{achemso}

\usepackage[utf8]{inputenc}
\usepackage[T1]{fontenc} 
\usepackage[version=4]{mhchem}
\usepackage{xcolor}	

\author{Suman Sarkar}
\affiliation[1]{LuMIn–Lumière, Matière et Interfaces,Université Paris-Saclay, ENS Paris-Saclay, CentraleSupelec, CNRS, 91400 Orsay, France}
\author{Hugo Levy-Falk}
\affiliation[6]{National Institute of Optics (CNR-INO), c/o LENS via Nello Carrara 1, Sesto Fiorentino 50019, Italy}
\author{Océane Capelle}
\affiliation[1]{LuMIn–Lumière, Matière et Interfaces,Université Paris-Saclay, ENS Paris-Saclay, CentraleSupelec, CNRS, 91400 Orsay, France}
\author{Daniel Medina-Lopez}
\affiliation[2]{Université Paris-Saclay, CEA, CNRS, NIMBE, LICSEN, 91191 Gif-sur-Yvette, France}
\author{Cynthia Banga-Kpako}
\affiliation[2]{Université Paris-Saclay, CEA, CNRS, NIMBE, LICSEN, 91191 Gif-sur-Yvette, France}
\author{Kenji Watanabe}
\affiliation[3]{Research Center for Functional Materials, National Institute
for Materials Science, 1-1 Namiki, Tsukuba 305-0044, Japan}
\author{Takashi Taniguchi}
\affiliation[4]{International Center for Materials Nanoarchitectonics, National Institute for Materials Science, 1-1 Namiki, Tsukuba 305-0044, Japan}
\author{Yannick Chassagneux}
\affiliation[5]{Laboratoire de Physique de l’Ecole normale supérieure ENS, Université PSL, CNRS, Sorbonne Université, Université de Paris, 24 rue Lhomond, 75005 Paris, France}
\affiliation[5]{Laboratoire de Physique de l’Ecole normale supérieure ENS, Université PSL, CNRS, Sorbonne Université, Université de Paris, 24 rue Lhomond, 75005 Paris, France}
\author{Christophe Voisin}
\affiliation[5]{Laboratoire de Physique de l’Ecole normale supérieure ENS, Université PSL, CNRS, Sorbonne Université, Université de Paris, 24 rue Lhomond, 75005 Paris, France}
\author{St\'ephane Campidelli}
\affiliation[2]{Université Paris-Saclay, CEA, CNRS, NIMBE, LICSEN, 91191 Gif-sur-Yvette, France}
\author{Jean-S\'ebastien Lauret}
\email{lauret@ens-paris-saclay.fr}
\affiliation[1]{LuMIn–Lumière, Matière et Interfaces,Université Paris-Saclay, ENS Paris-Saclay, CentraleSupelec, CNRS, 91400 Orsay, France}

\title{Investigation of single graphene quantum dots - hexagonal boron nitride heterostructures}


\begin{document}

\begin{tocentry}

 \includegraphics[scale=0.28]{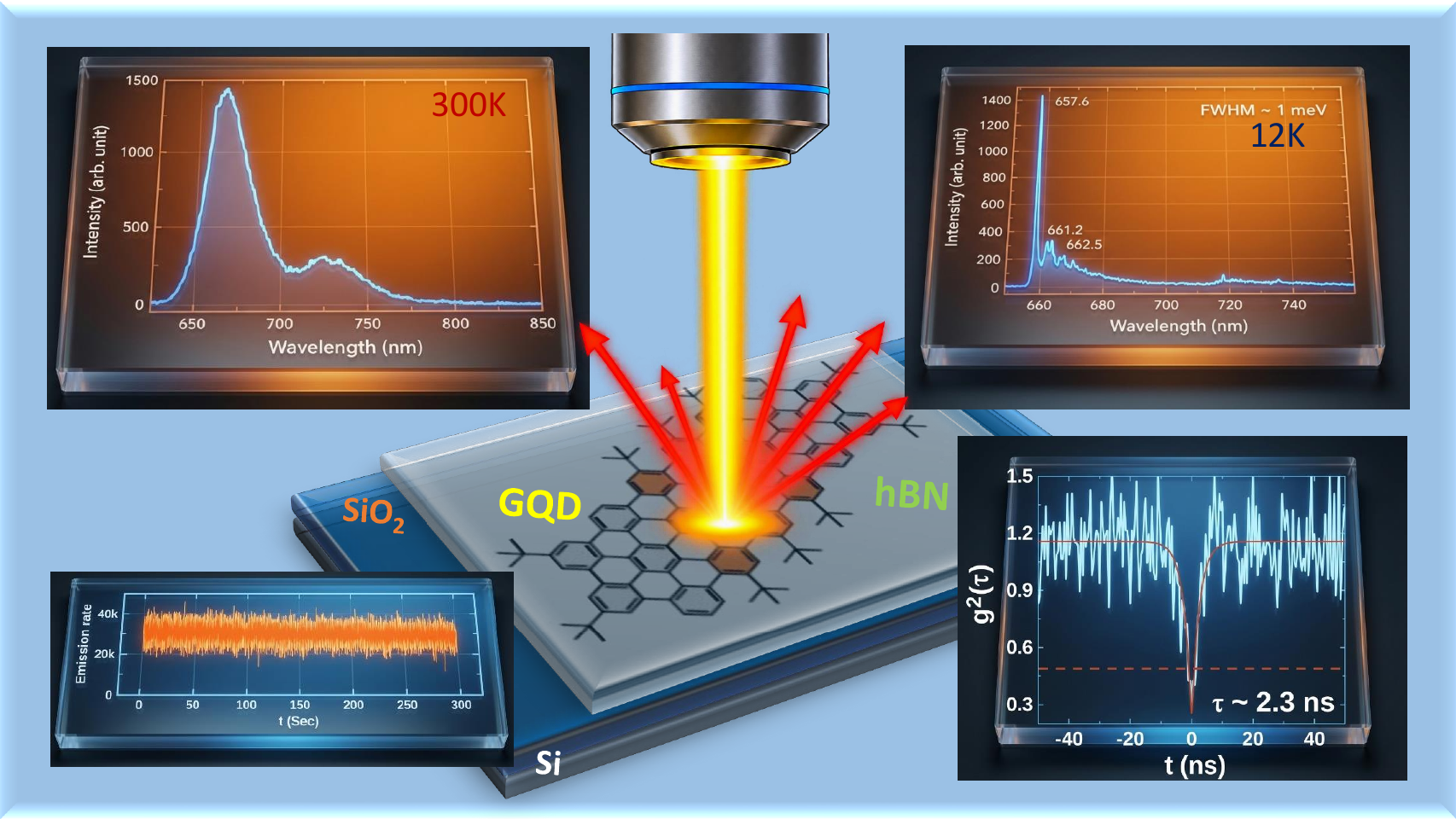}

\end{tocentry}

\begin{abstract}
hBN is a promising surface for hosting single emitters, particularly for quantum sensing applications.  Here, we show that it is possible to isolate single graphene quantum dots, quantum emitters with high fluorescence quantum yield and dipole moment, at the surface of hexagonal Boron Nitride. Their optical properties are investigated both at room and cryogenic temperatures. Linewidths close to the resolution of our setup (hundreds of $\mu$eV) are reported. A statistical study of hundreds of individual objects shows that the local environment of graphene quantum dots on the surface of hBN is highly diverse and that this diversity evolves with temperature. Finally, the observation of a modification in the vibronic coupling of graphene quantum dots at specific surface sites paves the way to engineering their optical properties by controlling hBN defects.
\end{abstract}

\vspace{0.5cm}

\begin{figure*}[t] 
\centering
\includegraphics[width=0.9\linewidth]{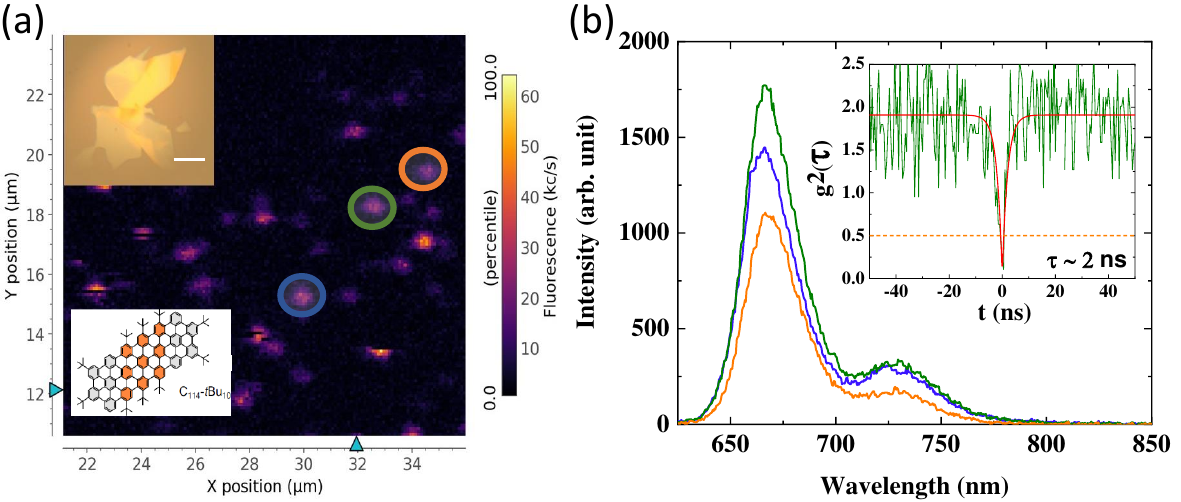} 
\caption{ Left: (a) Confocal PL map of the molecules on the hBN surface at room temperature ($\lambda_{ex}=594$~nm; I= $0.9 kW/cm^{2}$). (top inset) Optical micrograph of an exfoliated hBN flake with a scale bar of 5 µm. (bottom inset) $C_{114}$\textit{t}Bu$_{10}$ structure.  (b) Three typical PL spectra on three different diffraction-limited spots at~300K. Colors correspond to the circles in the confocal PL map. ($\lambda_{ex}=594$~nm; I= $0.9 kW/cm^{2}$; acquisition time: 30~s). Inset: Second-order correlation function as a function of time recorded on the green-circled diffraction-limited spot ($\lambda_{ex}=594$~nm; I= $0.9 kW/cm^{2}$).}
\label{fig:roomT}
\end{figure*}

\section{Introduction}

\begin{figure*}[t] 
\centering
\includegraphics[width=0.9\linewidth]{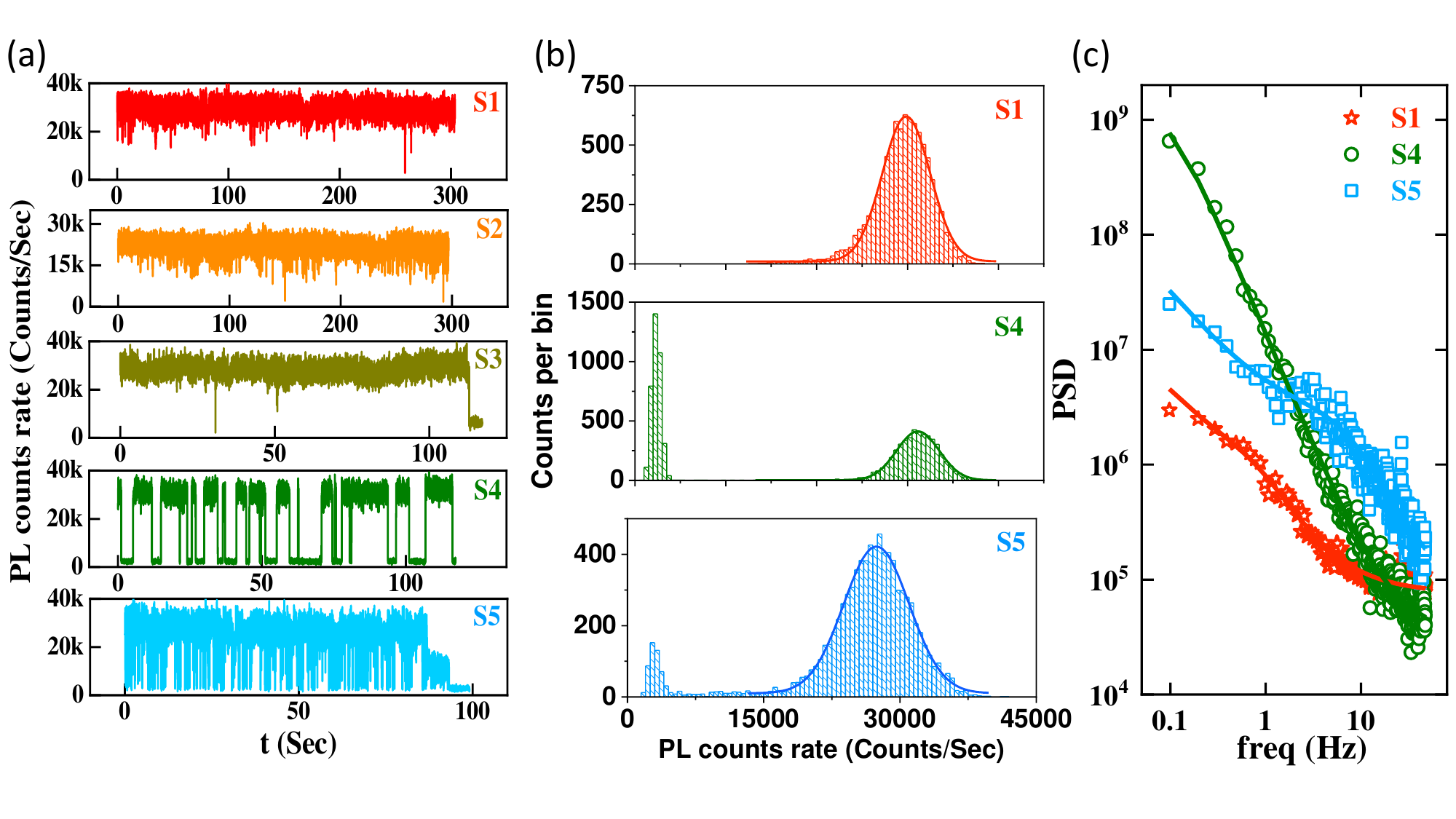}
\caption{ (a) Time traces of the PL count rate at an incident intensity of $0.9 kW/cm^{2}$ for five different diffraction-limited spots on the hBN surface at 300K. (b) Count-rate distributions for spots S1, S4, and S5. (c) Power spectral density with frequency for spots S1, S4 and S5.}
\label{fig:traces-roomT}
\end{figure*}

Sensing applications based on quantum emitters are among the most promising fields of quantum technology. Having the quantum emitters close to, or even directly on, a surface would be a valuable configuration for enhancing sensitivity, thanks to its closer proximity to the object being probed. One recently explored research direction is the use of color centers hosted in 2D materials, such as point defects in hexagonal boron nitride (hBN), which have been shown to exhibit interesting properties even near the surface \cite{FournierNCom2021, VBhBNVincent2026}. For instance, they are particularly promising for magnetometry measurements in van der Waals heterostructures \cite{Muetal2025}. In the same spirit, the hBN surface can host an ensemble of molecular emitters. The possibility, through organic chemistry, to tune the electronic and optical properties of molecules at will is a significant asset for such applications. For instance, it has been recently reported that an ensemble of pentacene molecules deposited on the hBN surface shows high optically detected magnetic resonance (ODMR) contrast and long coherence times \cite{zheng2026surfacescaffoldedmolecularqubit, zhou2026opticallyaddressablemolecularspins}. For sensing applications needing nanometer-scale resolution, using single quantum emitters is mandatory. Ideally, the emitter should have an intense zero-phonon line (high Franck-Condon Debye-Waller factor) with a Fourier-limited linewidth. However, when a single molecular quantum emitter on a surface is needed, the situation becomes complex. In fact, most of the time, single-molecule performances —specifically the photostability and the spectral purity of their zero-phonon lines (ZPLs)—are substantially compromised when they are positioned near the surface \cite{Musavinezhad2024}. To date, reports of molecules achieving sharp spectral signatures on surfaces are scarce. One very recent article reports on dibenzoterrylene (DBT) molecules evaporated onto the surface of an anthracene crystal directly in the cryostat chamber. The authors demonstrated nanoelectron-volt linewidths at 20 mK \cite {Mirzaei2025}. Another study showed 3,4,9,10-perylene tetracarboxylic dianhydride (PTCDA) adsorbed at step sites of a thin epitaxial film of $\text{KCl}$ on $\text{Ag}(100)$ exhibiting $1\ \mu\text{eV}$ broadening at $6\text{ K}$\cite{Marquardt2021}. Finally, free-base phthalocyanine ($\text{H}_2\text{Pc}$) deposited on an atomically thin $\text{NaCl}$ film grown on an $\text{Ag}(111)$ surface showed $500\ \mu\text{eV}$ spectral broadening at cryogenic temperatures\cite{Imada2021}. In these studies, the surface cleanliness appears to play a crucial role, and the fabrication processes are complex, particularly involving ultrahigh vacuum.

Recently, hBN has been shown to be a promising surface, even if, to the best of our knowledge, reports on single molecules on hBN remain scarce~\cite{Han2021, Smitetal2023, Haas2025, fang2026aromaticmolecularemittershexagonal}. In particular, single terrylene molecules show a linewidth only few times larger than the lifetime limit on hBN at cryogenic temperature\cite{Smitetal2023}. Likewise, a very recent report on perylene molecules shows enhanced spectral and intensity stability when sandwiched between hBN layers~\cite{fang2026aromaticmolecularemittershexagonal}. Moreover, specific adhesion sites on the hBN surface appear to enhance the emission properties of single molecules. In particular, some terrylene molecules exhibit a significant increase in their Franck-Condon-Debye-Waller factor when stacked at specific defect sites. This increase in the number of photons emitted at the zero-phonon line is a very promising property for sensing applications, particularly if it can be extended to other molecular quantum emitters.

Finally, the number of high-performance molecular quantum emitters remains remarkably small \cite{Adhikari2024,Toninelli2021}. In this context, we recently reported the synthesis of new, very large polycyclic aromatic hydrocarbon (PAH) molecules, namely graphene quantum dots (GQDs), whose emission wavelength can be tuned over 100~nm by stepwise increases in their length, with fluorescence quantum yields exceeding 90~$\%$ \cite{MedinaLopez2023}. Moreover, these GQDs have an intermediate size in comparison with previous single objects deposited on hBN. It possesses 41 aromatic cycles and a length of approximately 2.82~nm.  It is much larger than terrylene~\cite{Smitetal2023} and perylene molecules~\cite{fang2026aromaticmolecularemittershexagonal} with 5 and 7 aromatic cycles respectively. And it is much smaller than carbon nanotubes~\cite{noe_environmental_2018} with lengths of 200~nm and above. Therefore, the contact area of these nanographene compounds with the hBN surface will be very different. It might lead to different adhesion behaviour on the hBN surface.

In this article, we first demonstrate the possibility of isolating a single $C_{114}$\textit{t}Bu$_{10}$ GQD on the hBN surface, even at ambient conditions. We show that the emission can be very stable and relatively narrow at moderately low temperature (12~K). Moreover, we show that depending on the site on which they are attached, the optical response of GQDs on hBN varies widely. This highlights the diversity of the local environment on the hBN surface, even within a specific flake. Moreover, this dispersion in emission properties is shown to be more pronounced at cryogenic temperatures. Finally, the vibronic coupling in these very large GQDs can also be modified at the hBN surface, with some GQDs showing an enhanced ZPL. This highlights that the physical process underlying the enhanced properties of terrylene on hBN~\cite{Haas2025} can be extended to larger molecular emitters.\\

\begin{figure*}[h!!] 
\centering
\includegraphics[width=0.9\linewidth]{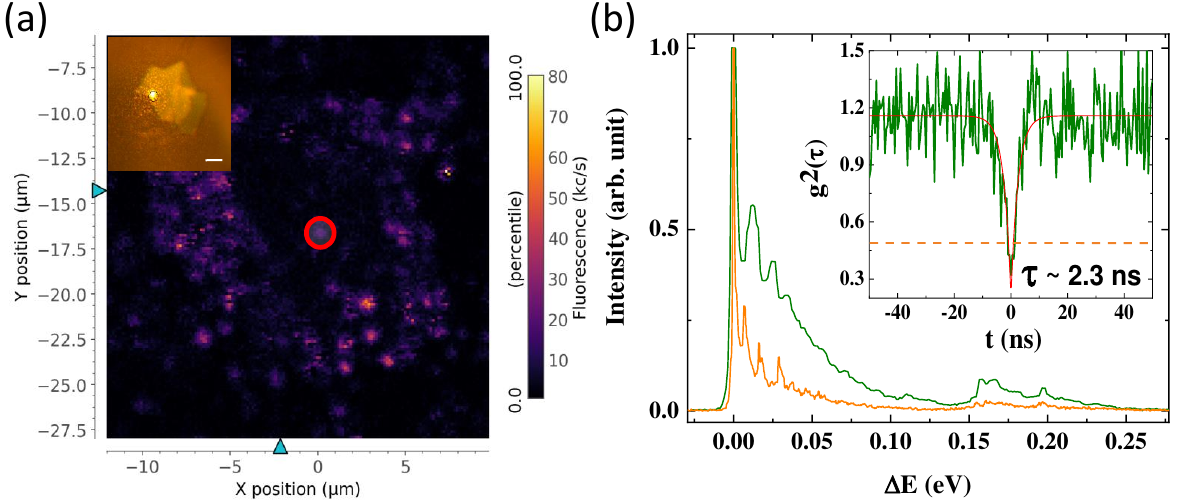} 
\caption{(a) Confocal PL map of the molecules on hBN surface at low temperature with incident intensity at $1.8 kW/cm^{2}$. Inset: Optical micrograph of exfoliated hBN flake with single-molecule deposition on surface with the scale bar of 5 µm. (b) Two typical PL spectra on different diffraction-limited spots at 12~K. The green one corresponds to the spot indicated by the red circle on the PL map. Inset: Second-order correlation function as a function of time delay recorded on the spot indicated by the red circle on the PL map.}
\label{PL-LowT}
\end{figure*}

\section{Results and discussion}

Recently, we reported on the synthesis of a new family of GQDs \cite{MedinaLopez2023}. In particular, we showed that the emission wavelength and the radiative lifetime can be tuned by adjusting the length of these rod-shaped GQDs\cite{MedinaLopez2023}. The ensemble spectroscopy of $C_{114}$\textit{t}Bu$_{10}$ GQD in solution in THF is depicted in Fig.~S1. In particular, the emission spectrum shows a zero-phonon line at 662~nm, along with vibronic replicas at 716~nm and 793~nm. The last two lines correspond to the coupling of the electronic ground state to C=C stretching modes in graphenoid structures. The fluorescence quantum yield in solution is above 90$\%$, and the excited-state lifetime is 2.6~ns.

\begin{figure*}[h!]
\centering
\includegraphics[width=0.9\linewidth]{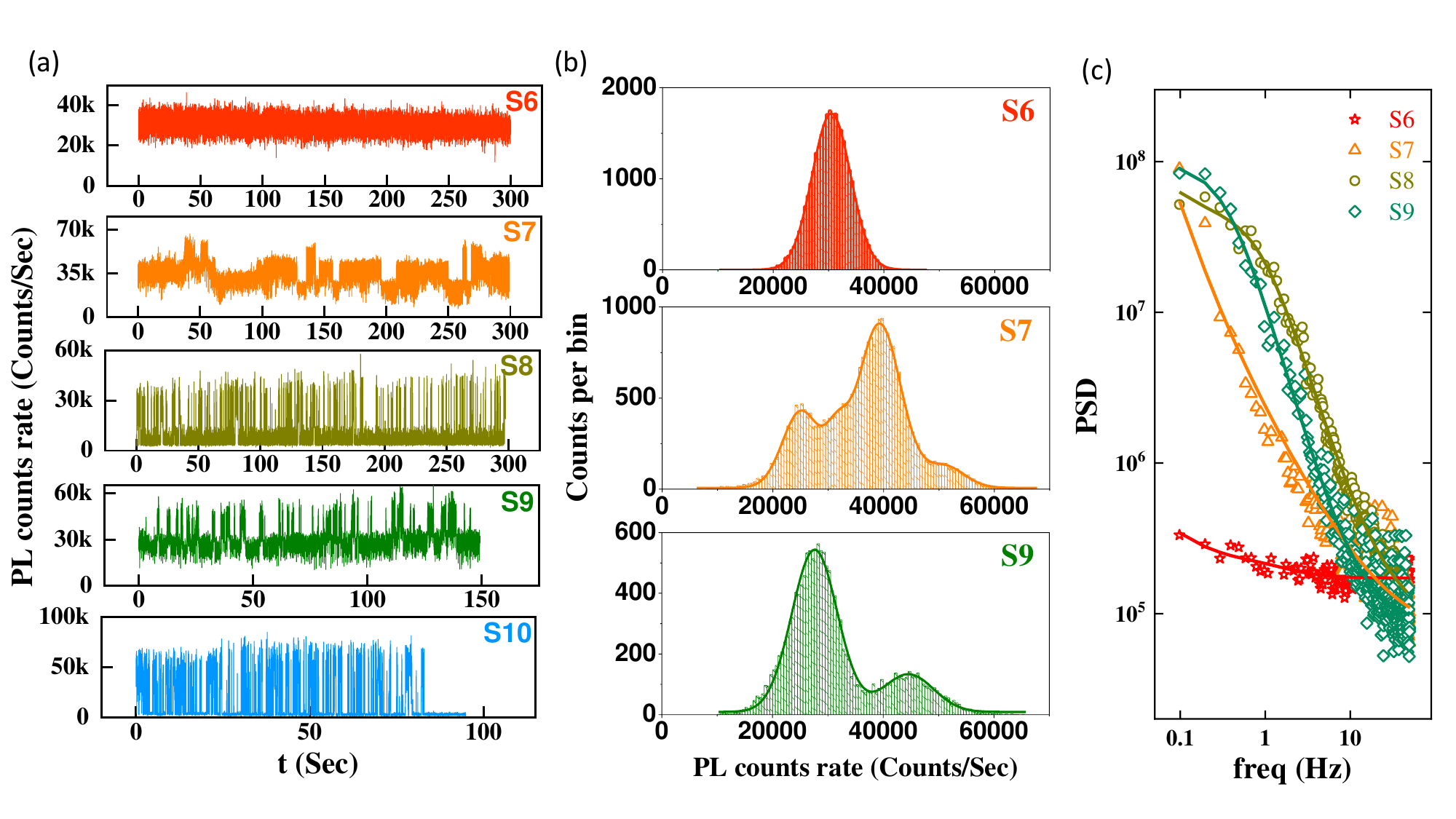}
\caption{(a) Time traces of PL count rate (spectrally integrated) are presented for five different diffraction-limited spots on the hBN surface, indicated as S6 to S10 at 12K. (b) The count-rate distributions are shown in the middle panel for S6, S7, and S9, respectively. (c). Power spectral density as a function of frequency for S6, S7, S8, and S9. The incident intensity is $1.8 kW/cm^{2}$.}
\label{stablility_lowT}
\end{figure*}

\begin{figure*}[h!] 
\includegraphics[scale=.32]{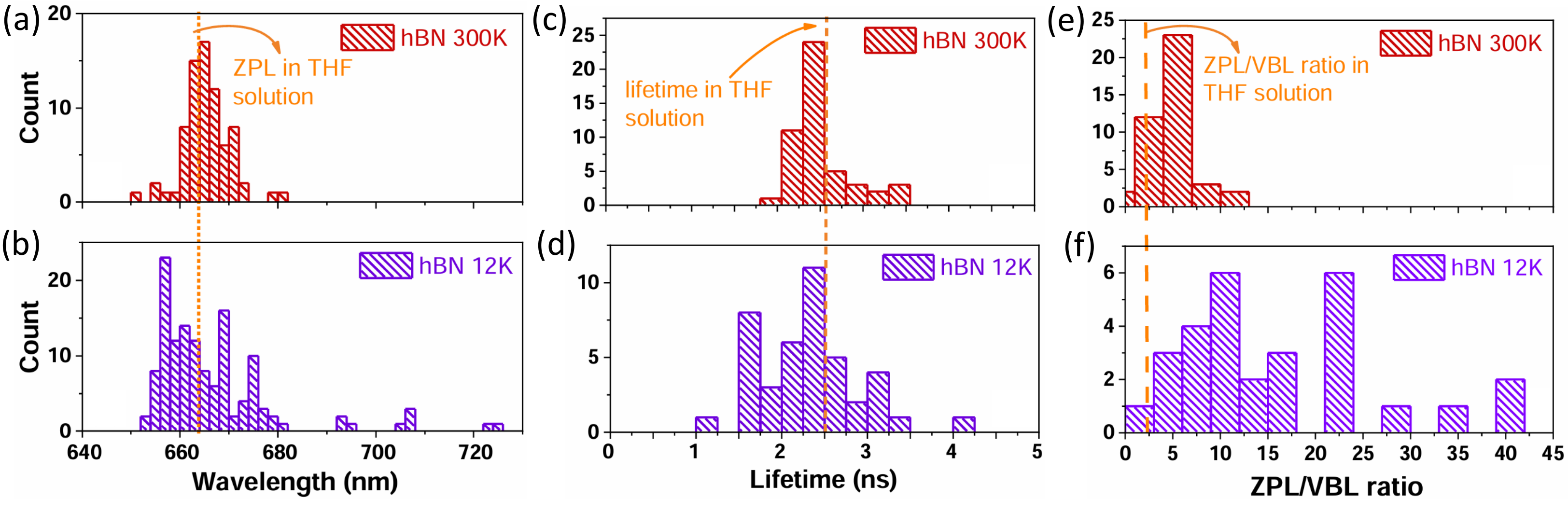}
\caption{ Statistical distribution of ZPL wavelength of GQD on hBN at room temperature (a) and 12K (b). Lifetime distribution of GQD on hBN at room temperature (c), and 12K (d). ZPL-to-VBL ratio distribution of GQD on hBN at room temperature (e), and 12K (f). The dotted orange line represents the values obtained in THF solution in ensemble spectroscopy.}
\label{stat}
\end{figure*}

A highly diluted solution of $C_{114}$\textit{t}Bu$_{10}$ was deposited by spin-coating onto exfoliated hexagonal boron nitride (hBN) flakes\cite{Krecmarovaetal2019} on a $\text{SiO}_2/\text{Si}$ substrate. The details of sample preparation is discussed in the method section. The top-left inset of Fig.~\ref{fig:roomT}(a) displays an optical micrograph of a representative hBN flake after molecular deposition. A confocal photoluminescence (PL) map reveals isolated diffraction-limited spots (Fig.~\ref{fig:roomT}(a)). Representative spectra from three individual spots are shown in Fig.~\ref{fig:roomT}(b), featuring spectral signatures of $C_{114}$\textit{t}Bu$_{10}$  characterized by a zero-phonon line (ZPL) and vibronic sidebands (VSBs) at $666\text{ nm}$ and $727\text{ nm}$, respectively. Second-order correlation measurements (inset of Fig.~\ref{fig:roomT}(b)) shows $g^{(2)}(0)$ gross value of $0.2$, well below the $< 0.5$ limit. It unambiguously demonstrates that an individual $C_{114}$\textit{t}Bu$_{10}$ has been isolated on the hBN surface. At larger delays, some bunching is observed with $g^{(2)}(\tau)>1$. It can be due to the presence of a metastable state below the bright singlet state at the origin of the GQD luminescence~\cite{Zhao2018} and to intensity blinking originating from local environment fluctuations. Notably, these experiments were conducted under ambient conditions. The persistence of a strong luminescence underscores the molecules' relatively high photostability on the hBN surface, despite exposure to atmospheric oxygen and moisture. Moreover, statistics on 75 single GQDs show a mean ZPL wavelength of 665~nm, close to the value in solution (662~nm). Likewise, time-resolved photoluminescence experiments recorded on 49 single GQDs yield a mean excited-state lifetime of 2.47~ns, very close to the value in solution. These measurements indicate that the high fluorescence quantum yield observed in solution is preserved for a single GQD on the hBN surface. Interestingly, we frequently observe a reduction in vibronic intensities relative to those of GQDs in other environments. In THF, the ZPL-to-1st VSB ratio is 2.5, whereas in the PS matrix, statistics from 68 molecules show a ZPL-to-1st VSB ratio between 2 and 4.5 (see Fig.~S2). On hBN, however, statistics reveal a wider dispersion ranging from 1.5 to 11, with a median of approximately 5 (see Fig.~\ref{stat}). This observation at room temperature is consistent with the increase of the Franck-Condon-Debye-Waller factor reported for single terrylene molecules on h-BN at cryogenic temperatures~\cite{Haas2025}. A more detailed discussion of this observation is given later in the article.

The room-temperature photostability under continuous-wave (CW) illumination at $594\text{ nm}$ varies among individual molecules even on the same flake. Fig.~\ref{fig:traces-roomT} presents a series of time-dependent emission traces from various diffraction-limited spots, revealing a wide range of photophysical behaviors and capturing the emission rate stability of $C_{114}$\textit{t}Bu$_{10}$ on the hBN surface. In spots S1 and S2, the GQDs exhibit stable emission with minimal blinking and no bleaching even after 300~s of continuous illumination.  Spot S3, however, displays a stable emission for over a hundred seconds and a characteristic single-step photobleaching event related to the death of the single GQD. For these stable GQDs, we use a Mandel parameter ($Q$) analysis to quantify deviations from Poissonian emission. $Q$ is defined as $\frac{\langle n^2\rangle -\langle n\rangle^2}{\langle n\rangle}-1$, with $\langle n\rangle$ the average number of photons. The closer $Q$ is to zero, the closer to a Poissonian distribution the emission is. Spots S1, S2 and S3 show an emission close to a Poissonian distribution with Mandel parameters Q=1.7, 2.1 and 1.9, respectively. Furthermore, we use power spectral density (PSD) to analyze the emitter's noise characteristics. The emitter S1 exhibits a classical $1/f$ flicker-noise profile in its PSD. It indicates that the GQD S1 is weakly coupled (Q=1.7) to a dense, continuous background of two-level systems. Another type of dynamics is observed in spot S4, where the molecule undergoes stochastic switching between one "bright" and one "dark" state at a remarkably slow rate. In some instances, the dark state persists for several seconds before luminescence resumes. Given these long timescales, this behavior is unlikely due to triplet-state population via intersystem crossing (ISC), as the ISC rate and triplet lifetime are of the order of $0.025\ \mu\text{s}^{-1}$ and $0.06\ \mu\text{s}^{-1}$\cite{LevyFalk2024Thesis, Zhao2018Thesis}. The PSD of emitter S4 shows a sharp $f^{-2}$ roll-off and appears to reach a plateau at low frequencies with a frequency cut-off of $\sim$0.1Hz (see SI for details). This analysis matches well with random telegraph noise with a characteristic time of a few seconds that can be the consequence of the coupling of the GQD to a nearby single two-level system (TLS), likely associated with environmental charge traps or defect sites in hBN \cite{Smitetal2023}. In other instances (spot S5), blinking occurs on a timescale of the order of $10\text{ ms}$, approaching the experimental binning time and suggesting a different TLS environment compared to spot S4. In Spot S5, the stochastic switching between "bright" and "dark" states is comparably faster than in Spot S4 but still significantly slower than the ISC process. The emitter S5 noise is a combination of a dense $1/f$ flicker-noise background and a fast, single-defect random-telegraph noise. All these observations are in stark contrast to what is observed in the polystyrene matrix, where molecular count rates are far more homogeneous, close to Poissonian statistics, and lack such pronounced blinking~\cite{LevyFalk2024Thesis}. This highlights the inhomogeneous local environment on the hBN surface.

\begin{figure*}[h!t] 
\centering
\includegraphics[width=0.9\linewidth]{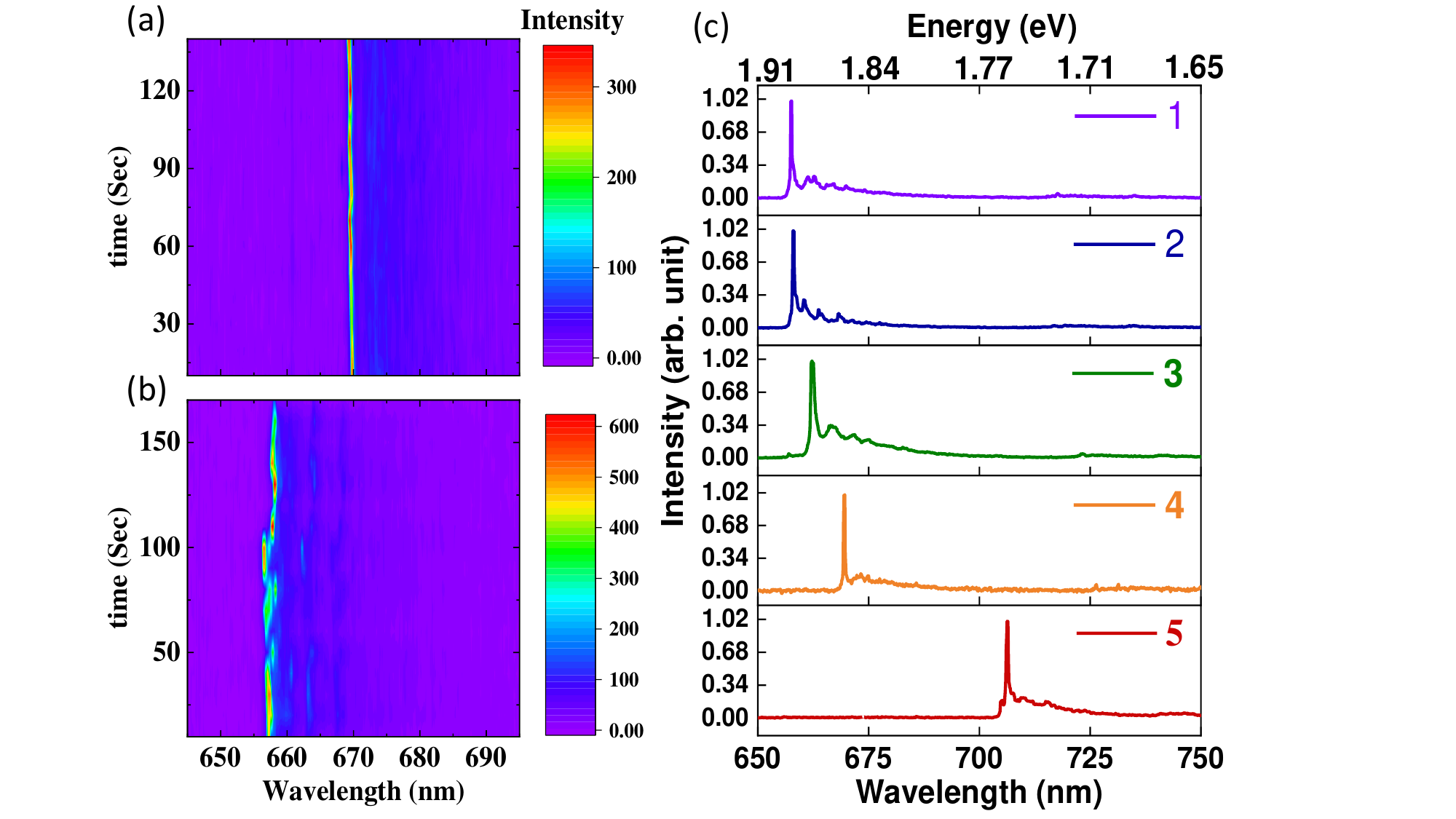}
\caption{(a)(b) Spectra recorded as a function of time (acquisition time: 10~s, excitation intensity: 1.8kW/cm$^{2}$) for two different molecules on the hBN surface at 12K. (c) PL spectra of five different molecule recorded at 12K with narrow linewidth and huge dispersion in the ZPL energy.}
\label{spectralstab}
\end{figure*}

Here, we highlight that we are dealing with single molecules on a surface. The surface's nature and molecular structure play a critical role in the spatial organization and optical properties of molecules. Notably, $C_{114}$\textit{t}Bu$_{10}$ molecules are highly highly unstable on $\text{SiO}_2$ substrates, typically photobleaching upon immediate excitation (see Fig.~S3). Moreover, we recently reported on the deposition of GQDs on the surface of methylammonium lead bromide perovskite~\cite{LevyFalk2026Collective}. Here, the GQDs tend to form small clusters, and no antibunching signatures were detected, even on diffraction-limited spots. It has been impossible to isolate single GQDs on this surface. Thus, the hBN surface is a promising platform for investigating individual GQDs on-surface, even at room temperature.

Low-temperature PL measurements were conducted at $12\text{ K}$ to further investigate the photophysics of $C_{114}$\textit{t}Bu$_{10}$  on hBN. Fig.~\ref{PL-LowT}(a) shows a confocal PL map of a representative hBN flake. The spectrum (green curve) obtained from diffraction-limited spots (Fig.~\ref{PL-LowT}b) reveals sharp emission features dominated by a strong zero-phonon line (ZPL) at $655.6\text{ nm}$(1.891~eV). This is accompanied by low-energy vibrational replicas at $\sim$14.5~meV and $\sim$29~meV, alongside with vibronic signatures at 159~meV and 169~meV. The sidebands at low energy (near the ZPL) are fingerprints that allow to distinguish GQD from other emitters on the surface. Here, the intensity ratio between the ZPL and vibronic sidebands is typical of that observed in other environments, such as a polystyrene matrix or a molecular crystal~\cite{Trung2026}. Second-order correlation measurements (Fig.~\ref{PL-LowT}, inset) yield a $g^{(2)}(0)$ gross value of $0.3$, confirming that the single-molecule emitters remain stable on the hBN surface throughout the vacuum pumping and cryogenic cooling cycles. 

Building on our room-temperature analysis, we extended the photostability study to cryogenic temperatures ($12\text{ K}$). We monitored photon emission rates to identify bleaching events, blinking dynamics, and deviations from Poissonian distribution. Fig.~\ref{stablility_lowT} compiles five typical time traces from different spots, illustrating the diverse photophysical landscape at low temperature. Several key behaviors were observed, including prolonged stability, multi-state fluctuations, variable blinking, and discrete bleaching. Many emitters remained stable throughout the entire measurement period without undergoing photobleaching (spot S6). Some spots exhibited stochastic switching between two or more distinct bright/grey states (S7 and S9). Blinking rates varied significantly across different spots, ranging from resolvable transitions (S8 and S9) to fast dynamics near our detection bin size of 10~ms on S10. In several instances, the emission terminated via a single-step bleaching event (Spot 10)—further confirming the single-molecule nature of these emitters. The count-rate distributions illustrate this diversity of behaviors, particularly the differences between room and cryogenic temperatures. Spot S6 shows a single Gaussian count-rate distribution with a small Mandel parameter Q=3, together with a flat PSD (slope $\sim$0) characteristic of a clean quantum emitter weakly coupled to environmental instabilities. The count-rate distribution of emitter S7 shows blinking between at least 4 states, a behavior not observed at room temperature. Moreover, the lower-count-rate state is nonzero in contrast to what is observed at room temperature. Its PSD shows combined $1/f$ flicker noise and ultra-low-frequency $1/f^2$ red noise behavior \cite{Sarkar2019}. Emitter S7 may be embedded in a disordered, multi-trap surface bath. Emitter S8 is a heavily perturbed emitter strongly coupled to a single, high-proximity two-level defect trap, which produces a Lorentzian PSD curve (a plateau at low frequency and f$^{-2}$ at higher frequencies). Emitter S9 is modulated by the same type of discrete two-level defect trap but may have a different coupling, resulting in a lower frequency cut-off in the Lorentzian noise floor. We have discussed and shown in detail the fitting model and parameters for the individual PSDs of these emitters in the supplementary information section. In contrast to room temperature measurements, at low temperatures the emitters can exhibit a grey state — an intermediate emission level with a count rate approximately 50 percent of the bright state — rather than fully switching to the dark state.

To evaluate the spectral stability of single $C_{114}$\textit{t}Bu$_{10}$ molecules on hBN, we investigated the time-dependent evolution of the zero-phonon line (ZPL) and vibronic sidebands (VSBs). Fig.~\ref{spectralstab} presents two typical 2D spectral maps illustrating different stability regimes. The emitter in Fig.~\ref{spectralstab}(a) exhibits relatively high spectral stability in its ZPL position. A second spot (Fig.~\ref{spectralstab}(b)) shows much higher spectral diffusion. This diffusion is characterized by large-scale jittering—on the order of $1\text{--}2\text{ nm}$ ($\sim$5~meV) from the mean peak position. Notably, the vibrational modes appear to follow the same jittering patterns as the ZPL, suggesting that the entire electronic-vibronic manifold shifts in unison due to local environmental fluctuations. However, because our acquisition times range from seconds to tens of seconds, these measurements likely represent a temporal average of faster underlying emission dynamics.

The spectral characteristics of $C_{114}$\textit{t}Bu$_{10}$ on hBN were statistically analyzed across multiple flakes and experimental runs. A distinct class of emitters exhibits narrow ZPLs at $12\text{ K}$, with the full width at half maximum (FWHM) of approximately a few hundred $\mu$eV, which is close to the resolution limit of our current setup using a 600 lines/mm grating. The presence of spectral jittering over the acquisition integration time can introduce additional broadening, suggesting that the true, intrinsic linewidth may be significantly narrower. Here, we note that the sample temperature achievable with our current setup is at best 12~K, which is too high to expect a lifetime-limited linewidth \cite{tamarat_ten_2000}. Fig~\ref{PL-LowT} (orange curve) and Fig.~\ref{spectralstab}(c) displays representative spectra with narrow ZPLs. The ZPL positions are highly dispersive, ranging from $657\text{ nm}$ to $705\text{ nm}$.  To quantify the spectral distribution of the emitters, we summarized the zero-phonon line (ZPL) positions in two comparative histograms for measurements at $300\text{ K}$ ($N = 75$ spots) and $12\text{ K}$ ($N = 132$ spots), as shown in Fig.\ref{stat}. At room temperature, the ZPL distribution is relatively narrow and centered around $665\text{nm}$. In contrast, the $12\text{ K}$ data reveal a significantly broader spectral dispersion of ZPL positions. While a majority of the molecules exhibit ZPLs between $657\text{ nm}$ and $662\text{ nm}$, a substantial subset of emitters displays a pronounced redshift beyond $675\text{ nm}$, with some extending to $725\text{ nm}$. We also performed a statistical analysis of the excited-state lifetimes at $12\text{ K}$. Compared to room-temperature measurements, the lifetime distribution on hBN at $12\text{ K}$ is significantly more dispersive, spanning from $1.5\text{ ns}$ to $4.1\text{ ns}$. In this regime, fewer than 50 percent of the molecules maintain lifetimes within the $1.9\text{--}2.4\text{ ns}$ range characteristic of room temperature. The increased dispersion in both the ZPL wavelength and the excited-state lifetime demonstrates that the local environment of hBN is modified at cryogenic temperature. At room temperature, the GQDs interact with defects whose properties fluctuate at a high rate due to efficient trapping-detrapping of charges. This leads to a mean local field that blurs the contribution of each defect. On the contrary, the decrease in temperature stabilize the defect properties leading to a discretization of the interaction. This might explain the count rate distribution with several states observed at cryogenic temperatures. Our results suggest that GQDs can couple to single TLS as well as to several ones. The situation is therefore complex. Recording the luminescence from the same spot over the range 300~K to 12~K would provide valuable insight into the mechanisms underlying the modification of GQD photophysics at the hBN surface. Modifications to our homemade microphotoluminescence setup are ongoing to enable these experiments.

Finally, the spectra reported in Fig.~\ref{PL-LowT} (orange curve) and Fig.~\ref{spectralstab} show clearly that the vibronic replica can be drastically reduced. This is particularly true for the C=C mode that almost disappears. On these spectra, the ZPL superimposed on a low vibronic sideband. It is therefore difficult to easily separate the ZPL contribution to the one of vibronic replica. We think that decreasing the temperature down to few Kelvin might solve this issue. Nevertheless, in order to be more quantitative we decided to show a statistics of the amplitude ratio of the ZPL to the C=C vibronic replica (see Fig.\ref{stat}). For more than 1/3 of the GQDs, this ratio exceeds 20, indicating a strong reduction in vibronic coupling. T. de Haas and co-workers have reported a similar decrease in the vibronic replica intensities for terrylene molecules on hBN at 2~K \cite{Haas2025}. Their calculations show that terrylene adsorbs more strongly on specific defects (such as oxygen substitution at a nitrogen site) than on pristine hBN \cite{Haas2025}. The reduction of the vibronic coupling is attributed to electron transfer between the defect and the molecule. Our observation demonstrates that this reduction of the vibronic coupling on the hBN substrate can be extended to molecules other than terrylene. This paves the way for hBN surface engineering to monitor the optical properties of such single quantum emitters.

\subsection{Conclusion}

In conclusion, we have demonstrated that hexagonal boron nitride (hBN) serves as a good platform for the isolation and investigation of single $C_{114}$\textit{t}Bu$_{10}$ graphene quantum dots (GQDs) under ambient conditions. By precisely controlling the molecular density in THF, we achieved reliable single-molecule isolation on the hBN surface using a simple spin-coating technique. Cryogenic spectroscopy at $12\text{ K}$ revealed quite sharp zero-phonon lines (ZPLs). Concurrently, the low-temperature measurements revealed a highly dispersive distribution of ZPL positions that directly reflects the local environmental inhomogeneity of the hBN substrate \cite{Tran2018, Konthasinghe2019, Sontheimer2017, White2021}, which appears to evolve with temperature. Finally, in some cases, the electron-vibration coupling is reduced, leading to a higher percentage of photons in the ZPL. This modification is probably due to the presence of specific defects on which the molecule is attached. The next step will be to identify the nature of defects leading to these enhanced properties of quantum molecular emitters. In this context, experiments on hBN with controlled defects, implanted, for instance, by neutron or electron irradiation, are planned. This identification will drive the fabrication of dedicated hBN surface with good defects and lead to much more homogenous properties of the single emitters on the surface. This sounds very promising for sensing applications.

\section{Methods}

The graphene quantum dots $C_{114}$\textit{t}Bu$_{10}$ were synthesized according to literature procedure~\cite{MedinaLopez2023}. It is solubilized in anhydrous Tetrahydrofuran (THF). Given that the molar extinction coefficient for these specific GQDs in THF is currently undetermined, the solution concentration was standardized using optical density (OD) measurements. A primary stock solution was prepared to an OD of approximately 0.1 at 494 nm in a 1~cm length cuvette.

For single-molecule studies, the stock solution was diluted in THF to a target OD of 2$\times$10$^{-5}$. Prior to deposition, hexagonal boron nitride (hBN) flakes were mechanically exfoliated onto a SiO$_2$/Si substrate. No surface treatment of hBN flakes is performed. The diluted GQD solution was then deposited via spin-coating at 1000~rpm with a controlled acceleration of 1000~rpm.s$^{-1}$ for 180s. This procedure ensures a uniform distribution of molecules across the hBN flakes while minimizing solvent residues.

All optical measurements were conducted using a custom-built confocal microscope capable of both ambient and cryogenic operation. Samples were excited using a 594 nm continuous-wave (CW) laser (Cobolt Mambo 100). For TCSPC measurements, we used a pulsed laser with 570 nm excitation, a 60 MHz pulse rate, and a PicoHarp 300 (PicoQuant) card. The excitation beam was focused onto the sample using a high-numerical-aperture objective 0.95NA, (Olympus MPLAPON100X), which also served to collect the resulting photoluminescence (PL).

Excitation and emission paths were separated by a dichroic beamsplitter (Chroma zt 594 RDC). The collected PL was spatially filtered through a 75µm pinhole to achieve a confocal configuration. Residual laser scattering was suppressed using a long-pass filter (Thorlabs FELH0600);

For spatial imaging, raster scans were recorded using silicon avalanche photodiodes (APDs, Excelitas SPCM-AQR-13) interfaced with a dedicated acquisition card (National Instruments PCIe-6323). Hardware control and data visualization were managed via a custom Python-based software suite~\cite{BINDER201785}.

Spectral data were acquired using a high-resolution monochromator (Princeton Instruments SP-2300) equipped with a liquid-nitrogen-cooled CCD camera (Princeton Instruments PyLoN:100BR eXcelon). To determine the quantum purity of the emitters, second-order photon correlation ($g^{(2)}(\tau)$) measurements were performed using a Hanbury Brown and Twiss (HBT) configuration. Photon arrival times were recorded using a high-resolution TCSPC card (Swabian Time Tagger 20) with a temporal resolution sufficient to resolve the antibunching dip at zero delay.



\begin{acknowledgement}

This work has been financially supported by Agence Nationale de la Recherche: ANR-22-
CE47-0001-03, ANR-24-CE30-5502-02, ANR-25-CE29-3276. This work received government funding under the France 2030 program (QuanTEdu-France), reference number ANR-22-CMAS-0001. This work has been supported as part of France 2030 program "ANR-11-IDEX-0003"

\end{acknowledgement}


\bibliography{1} 


\newpage
\onecolumn
\setcounter{figure}{0}
\renewcommand{\thefigure}{S\arabic{figure}}

\begin{center}
\Large \textbf{Supporting Information - Investigation of single graphene quantum dots - hexagonal boron nitride heterostructures}\\
\end{center}

\textbf{Ensemble Study in Solution}

\begin{figure*}[h!] 
\centering
\includegraphics[width=0.9\linewidth]{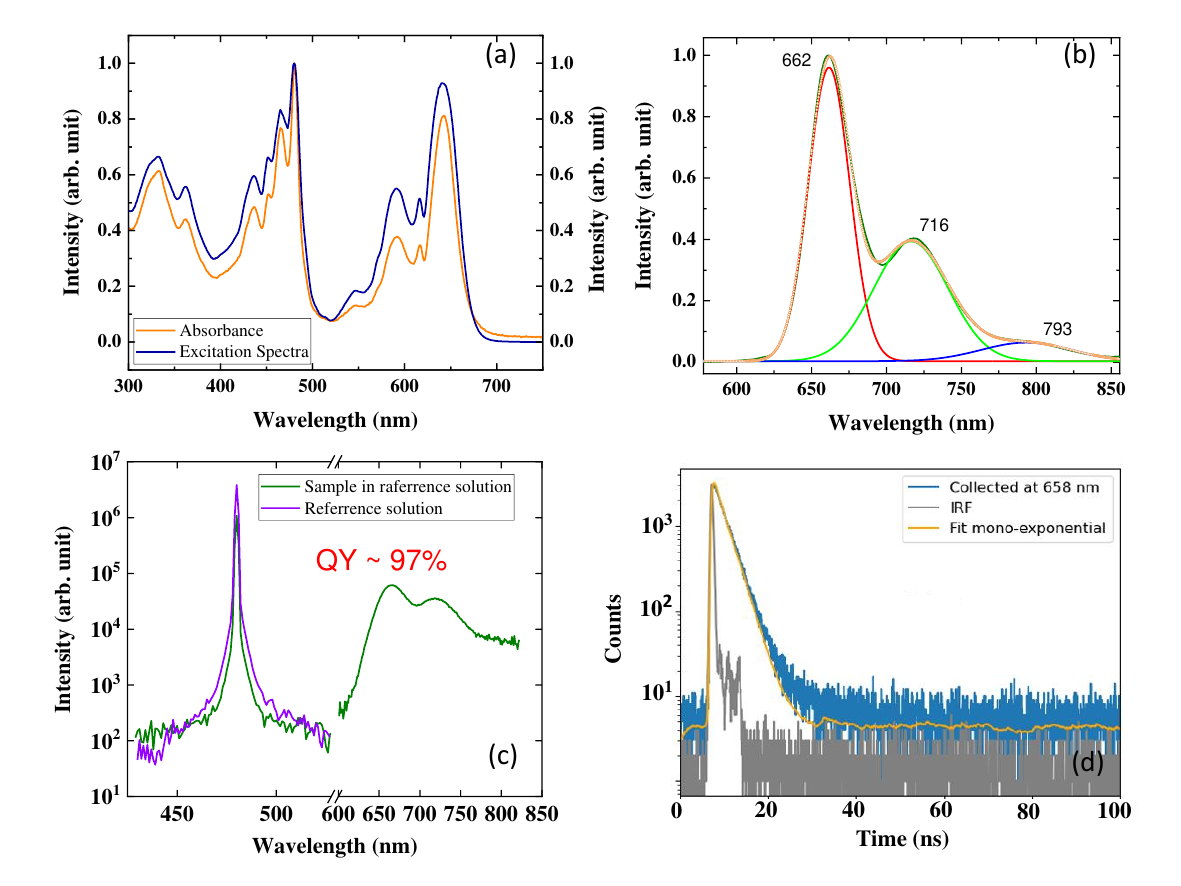}
\caption{Ensemble measurement of C$_{114}$tBu$_{10}$ in THF solution:  (a) Normalized absorbance and excitation spectra; (b) Normalized emission spectra showing ZPL, 1st VBL and 2nd VBL. (c) QY measured on the same solution of GQD.}
\label{insolution}
\end{figure*}

Fig.~\ref{insolution} shows the normalized absorbance and excitation spectra of C$_{114}$tBu$_{10}$ in THF. The excitation spectrum, recorded at an emission wavelength of 660 nm, demonstrates an excellent match with the absorption profile. This high spectral congruency, observed at an optical density (OD) of 0.1, confirms the high solubility of C$_{114}$tBu$_{10}$ and suggests a negligible degree of molecular aggregation in THF. An inspection of the absorption and excitation spectra reveals three prominent features at 465~nm, 480~nm, and 640~nm. Time-dependent density functional theory (TDDFT) calculations attribute these peaks to electronic transitions from S$_0$ $\rightarrow$ S$_{10}$, S$_0$ $\rightarrow$ S$_5$, and S$_0$ $\rightarrow$ S$_1$, respectively \cite{MedinaLopez2023}. The S$_0$ $\rightarrow$ $S_1$ transition is longitudinally polarized along the molecular axis. The photoluminescence (PL) spectrum in solution is shown in Fig.~\ref{insolution}b, comprising three distinct peaks at 662 nm, 716 nm, and 793 nm. The peak at 662 nm corresponds to the zero-phonon line (ZPL), while the features at 716 nm and 793 nm are vibronic replicas associated with C=C bond-stretching modes. These replicas are characterized by an energy separation of approximately 140-170 meV.To determine the photoluminescence quantum yield (PLQY), we measured the emission of the C$_{114}$tBu$_{10}$ THF solution using an integrating sphere in an FS5 spectrometer (Edinburgh instruments). By calculating the ratio of emitted to absorbed photons, we determined a PLQY of 97 percent, as shown in Fig.~\ref{insolution}c.

\textbf{Suppression of the Vibronic Signature}

\begin{figure*}[h!] 
\centering
\includegraphics[width=0.6\linewidth]{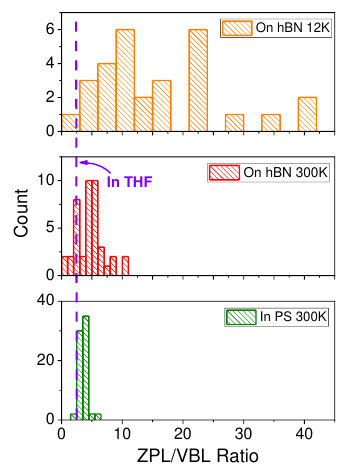}
\caption{ A statistical comparison of the ZPL-to-VBL ratio of C$_{114}$tBu$_{10}$ GQdss at low temperature on an hBN surface, at room temperature on an hBN surface, and in PS matrix is plotted in the stacked histogram, along with the value in THF solution shown with the dotted violet line.}
\label{vibronicratio}
\end{figure*}
We evaluated the ZPL-to-first-vibronic-replica intensity ratio across four conditions: in solution, embedded in a PS matrix at room temperature, on hBN at room temperature, and on hBN at low temperature, as shown in Fig.~\ref{vibronicratio}. Statistical analysis indicates that the vibronic signature is significantly suppressed when the molecules are adsorbed on hBN. At low temperatures, the ZPL-to-vibronic-band ratio can reach up to 40.\\

\newpage

\textbf{Single Molecules on a SiO$_2$ Substrate}\\

\begin{figure*}[h!] 
\centering
\includegraphics[width=0.7\linewidth]{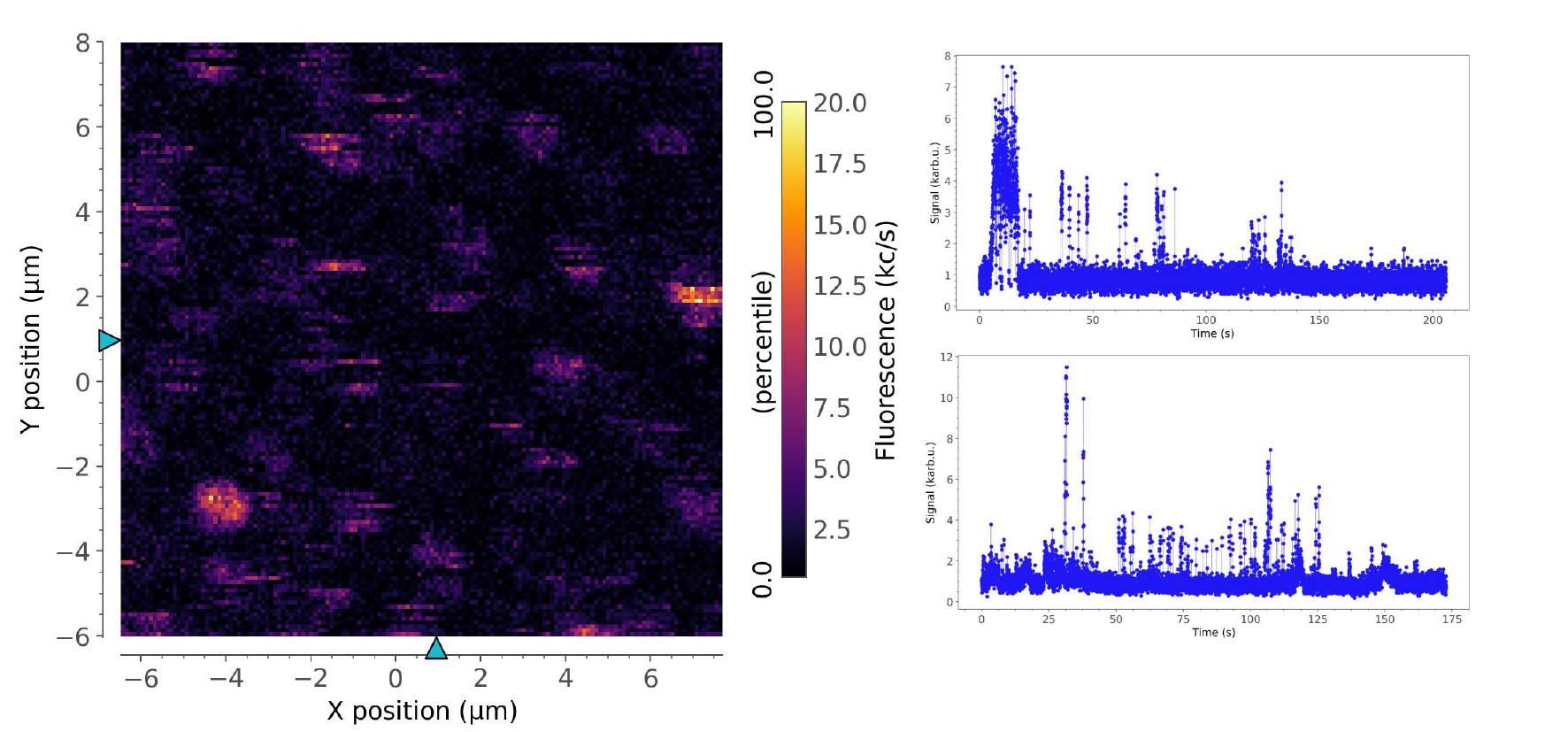}
\caption{ Left panel: An optical micrograph of C$_{114}$tBu$_{10}$ GQDs deposited on SiO$_2$. Right panel: Time trace of fluorescence count rate on two different spots on glass.The incident intensity is $0.65 kW/cm^{2}$.}
\label{onglass}
\end{figure*}

Characterizing the spectral signatures, confocal PL maps, or PL time traces of molecules deposited directly on SiO$_2$ proved challenging. Upon exposure to the excitation laser, the molecules on SiO$_2$ exhibited strong blinking followed by rapid, near-instantaneous photobleaching, as illustrated in Fig.~\ref{onglass}.

\textbf{Single-Molecule Study in a PS Matrix}

\begin{figure*}[h!] 
\centering
\includegraphics[width=0.6\linewidth]{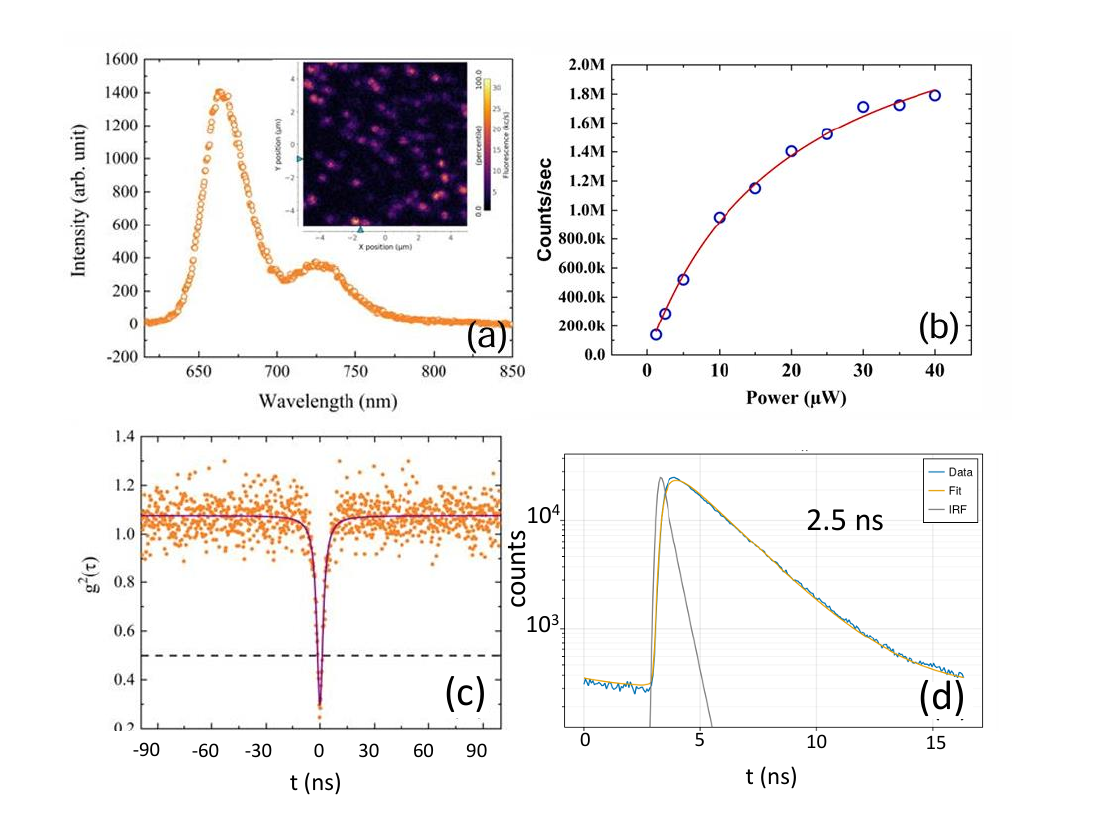}
\caption{(a) Emission spectra of C$_{114}$tBu$_{10}$ GQDs in PS matrix, inset: confocal PL map of molecules in PS matrix (b). A saturation plot of a typical diffraction-limited spot shows the power-dependent count rate. (c) Antibunching plot on a typical diffraction-limited spot in the PS matrix shows the $g^{(2)}(0)$ gross value of $0.2$; the dotted line shows the limit value of $ 0.5$ for a single emitter, and the solid curve is the bidirectional exponential fit to the antibunching plots. (d) TCSPC measurement on a typical diffraction-limited spot having a single decay time 2.5 ns. }
\label{singleGQDinPS}
\end{figure*}

Individual molecules were embedded in a polystyrene (PS) matrix. The primary objective of using an inert PS host is to isolate and characterize the spectral signature, photostability, and excited-state lifetime of single molecules in a neutral environment. These results serve as a fundamental reference for the subsequent study of single molecules on hexagonal boron nitride (hBN) surfaces. Fig.~\ref{singleGQDinPS}a displays a typical spectrum in the PS matrix, with the inset showing a PL confocal map with diffraction-limited spots. Fig.~\ref{singleGQDinPS}b presents a saturation plot of the emission count rate, demonstrating several million counts per second from a single emitter at saturation. Fig.~\ref{singleGQDinPS}c shows the photon antibunching signature of a single molecule; at zero delay, the $g^{(2)}(0)$ gross value drops to 0.2, confirming the single-photon nature of the emission. Finally, Fig.~\ref{singleGQDinPS}d shows a time-correlated single-photon counting (TCSPC) measurement yielding a lifetime of 2.5 ns. This single exponential decay represents the excited-state lifetime of the two-level system.\\

\textbf{PSD Analysis on hBN at Room and Low Temperatures}

To characterize the temporal intensity fluctuations of the photoluminescence (PL) count-rate time traces $x[n]$ ($n = 0, \dots, N-1$) sampled at an interval $\Delta t$ (sampling frequency $f_s = 1/\Delta t$), we evaluated the frequency-domain power spectral density (PSD).

\subsection{Power Spectral Density via Welch's Method}

The one-sided PSD was estimated using Welch's averaged periodogram method (\texttt{scipy.signal.welch}). Each time trace was partitioned into $M$ overlapping segments $x_m[n]$ of length $L = \min(1024, N)$ with $50\%$ overlap ($\lfloor L/2 \rfloor$ samples). For each segment, the constant mean was subtracted to suppress the zero-frequency offset:
\begin{equation}
\tilde{x}_m[n] = x_m[n] - \frac{1}{L}\sum_{j=0}^{L-1} x_m[j].
\end{equation}
Each mean-subtracted segment was multiplied by a length-$L$ Hann window $w[n] = \sin^2(\pi n / L)$ with total window energy $W_2 = \sum_{n=0}^{L-1} w[n]^2$. The single-segment one-sided periodogram at discrete frequencies $f_k = k f_s / L$ was computed as
\begin{equation}
P_{xx}^{(m)}(f_k) = \frac{c_k}{f_s \, W_2} \left| \sum_{n=0}^{L-1} w[n]\,\tilde{x}_m[n]\,e^{-i 2\pi k n / L} \right|^2,
\end{equation}
where $c_k = 1$ for $k = 0$ and $k = L/2$ (for even $L$), and $c_k = 2$ for $0 < k < L/2$. Averaging over all $M$ segments yields the PSD in units of $(\mathrm{counts\,s^{-1}})^2\,\mathrm{Hz}^{-1}$:
\begin{equation}
\mathrm{PSD}(f_k) = \frac{1}{M}\sum_{m=0}^{M-1} P_{xx}^{(m)}(f_k).
\end{equation}
In the implementation, the sampling rate was calculated as $f_s = 1/\langle\Delta t\rangle$, assuming uniform time sampling across each valid trace. Note that when $N \le 1024$, the estimator reduces to a single Hann-windowed periodogram ($M = 1$).

\begin{figure*}[h!] 
\centering
\includegraphics[width=1\linewidth]{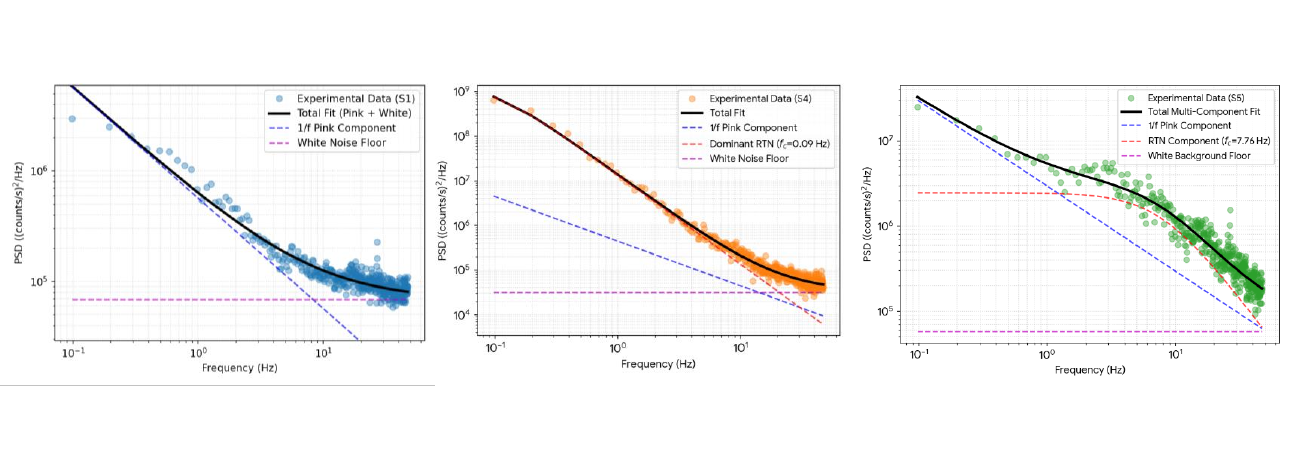}
\caption{Plot of PSD with frequency for the spots S1, S4, and S5 at room temperature, with their white noise, 1/f noise, and RTN noise components shown as dotted lines. The solid lines in each plot represent the total fit across all components.}
\label{PSD_roomT}
\end{figure*}

\begin{figure*}[h!] 
\centering
\includegraphics[width=1\linewidth]{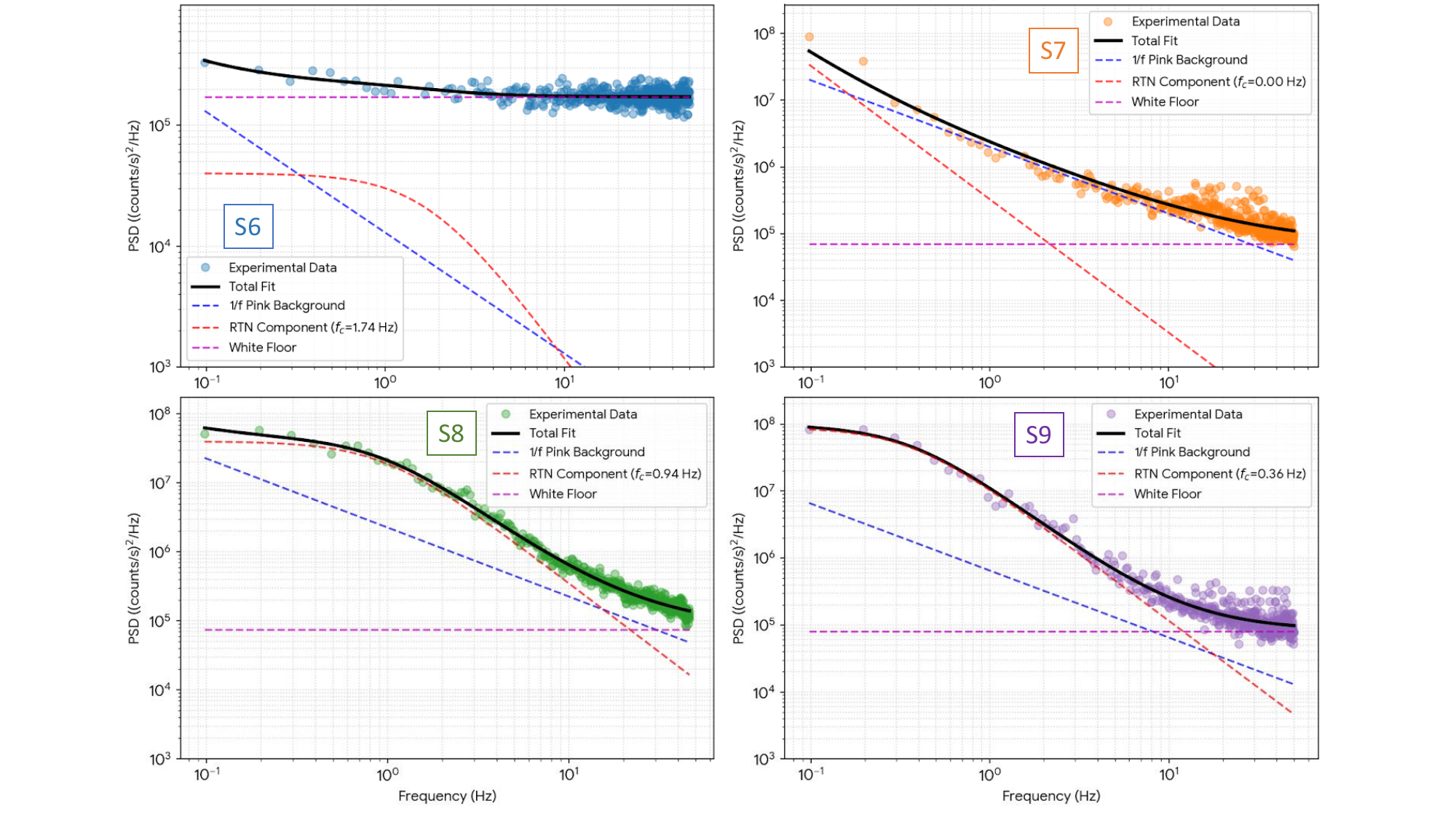}
\caption{Plot of PSD with frequency for the samples S6, S7, S8, and S9 at low temperature, with their white noise, 1/f noise, and RTN noise components shown as dotted lines. The solid lines in each plot represent the total fit across all components.}
\label{PSD_LowT}
\end{figure*}

As discussed in the main article, the power spectral density (PSD) of the time traces for three samples (S1, S4, and S5) is presented in Fig.~\ref{PSD_roomT}. The experimental data were fitted using a comprehensive noise model that accounts for white background noise (originating from shot noise), pink noise (arising from multiple two-level systems), and random telegraph noise (RTN) governed by a specific two-level system modulating the emission rate. The total modeled noise $$\text{PSD}(f) = \frac{A_{\text{pink}}}{f} + \frac{A_{\text{rtn}}}{1 + \left(\frac{f}{f_c}\right)^2} + C$$ is in excellent agreement with the experimental results. Similarly, at low temperatures, the four emitters analyzed (S6, S7, S8, and S9) also demonstrate contributions from these same noise components, as shown in Fig.~\ref{PSD_LowT}.

\newpage

\textbf{Control Experiments}\\
\begin{figure*}[h!] 
\centering
\includegraphics[width=0.9\linewidth]{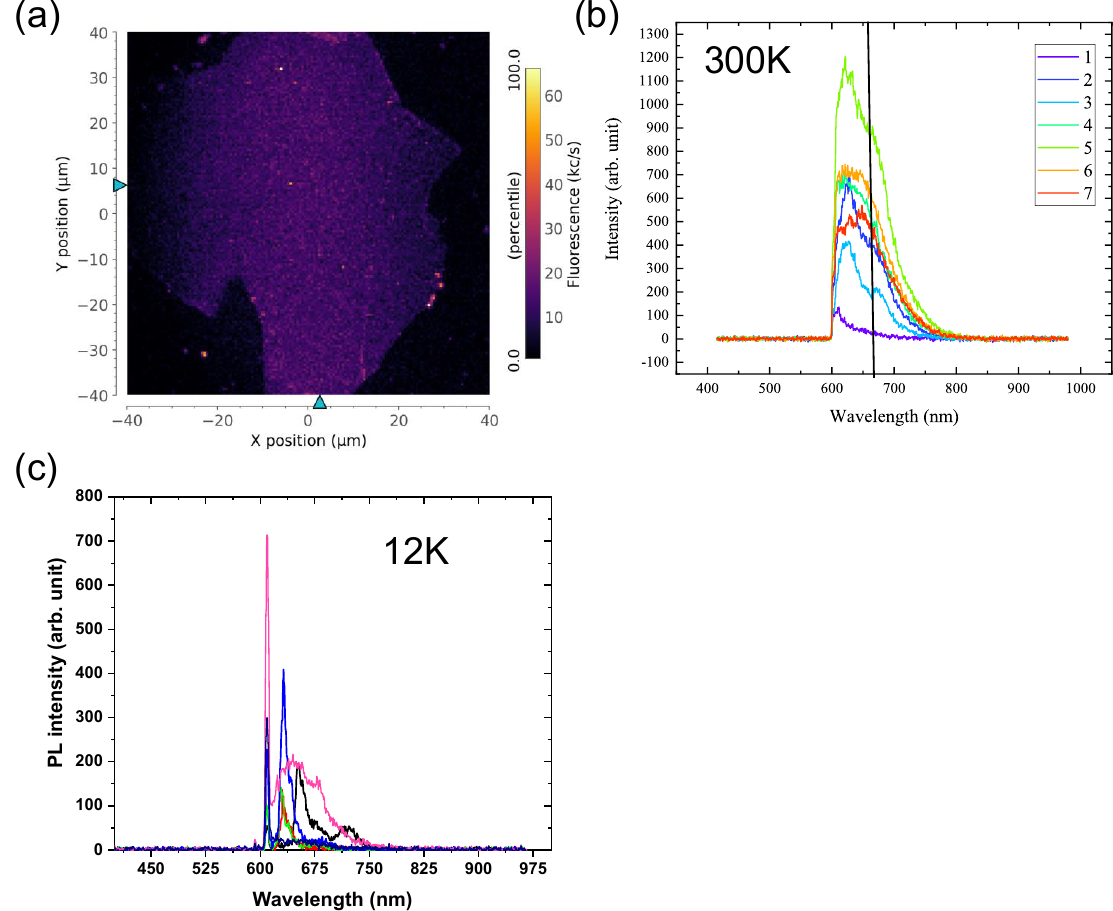}
\caption{(a) PL micrograph of hBN flake after spincoating with THF solution without the molecules. (b)Typical spectra recorded on bright spots recorded at 300K. (c) Typical spectra recorded on bright spots recorded at 12K. }
\label{counter_exp}
\end{figure*}
To confirm that the observed luminescence originates from the C$_{114}$tBu$_{10}$ GQDs rather than intrinsic hBN defects or external contaminants, several rigorous control experiments were performed. Initially, as-exfoliated hBN flakes on SiO$_2$/Si wafers were characterized at room temperature. Confocal PL mapping of multiple flakes revealed an almost complete absence of stable, diffraction-limited emitters. The few fluorescent features observed were highly unstable, exhibited broad spectral profiles, and underwent near-instantaneous photobleaching under ambient conditions. In a second set of control experiments, high-purity THF (without GQDs) was spin-coated onto bare hBN flakes. As with the untreated flakes, no stable graphene quantum dot (GQD)-like emission was detected at room temperature. Statistical analysis of several flakes showed that the rare background features predominantly exhibited ZPLs at wavelengths below 650~nm (see Fig.~\ref{counter_exp}). Likewise, experiments has been performed at cryogenic temperatures. Some typical spectra that might be confused with those of GQDs are plotted on Fig.~\ref{counter_exp}(c). All the ZPL-like lines are located below 654~nm and the shape is still very different from those of GQDs at low T.
These sparse impurities likely originate from solvent residues or adhesive contaminants.  To ensure the fidelity of our C$_{114}$tBu$_{10}$ assignments, we established a strict spectral filter, selecting only emitters with ZPL positions above 655~nm. Notably, the C$_{114}$tBu$_{10}$ molecules exhibit high stability and single-photon emission at room temperature—a regime where intrinsic impurity and defect luminescence from the hBn substrate is largely absent. In several instances, mapping the exact same hBN flakes before and after C$_{114}$tBu$_{10}$ deposition confirmed that high-quality, stable emitters appeared exclusively after GQD functionalization.\\

\textbf{Excitation Polarization of Molecules on the hBN Surface}\\

\begin{figure*}[h!] 
\centering
\includegraphics[scale=0.4]{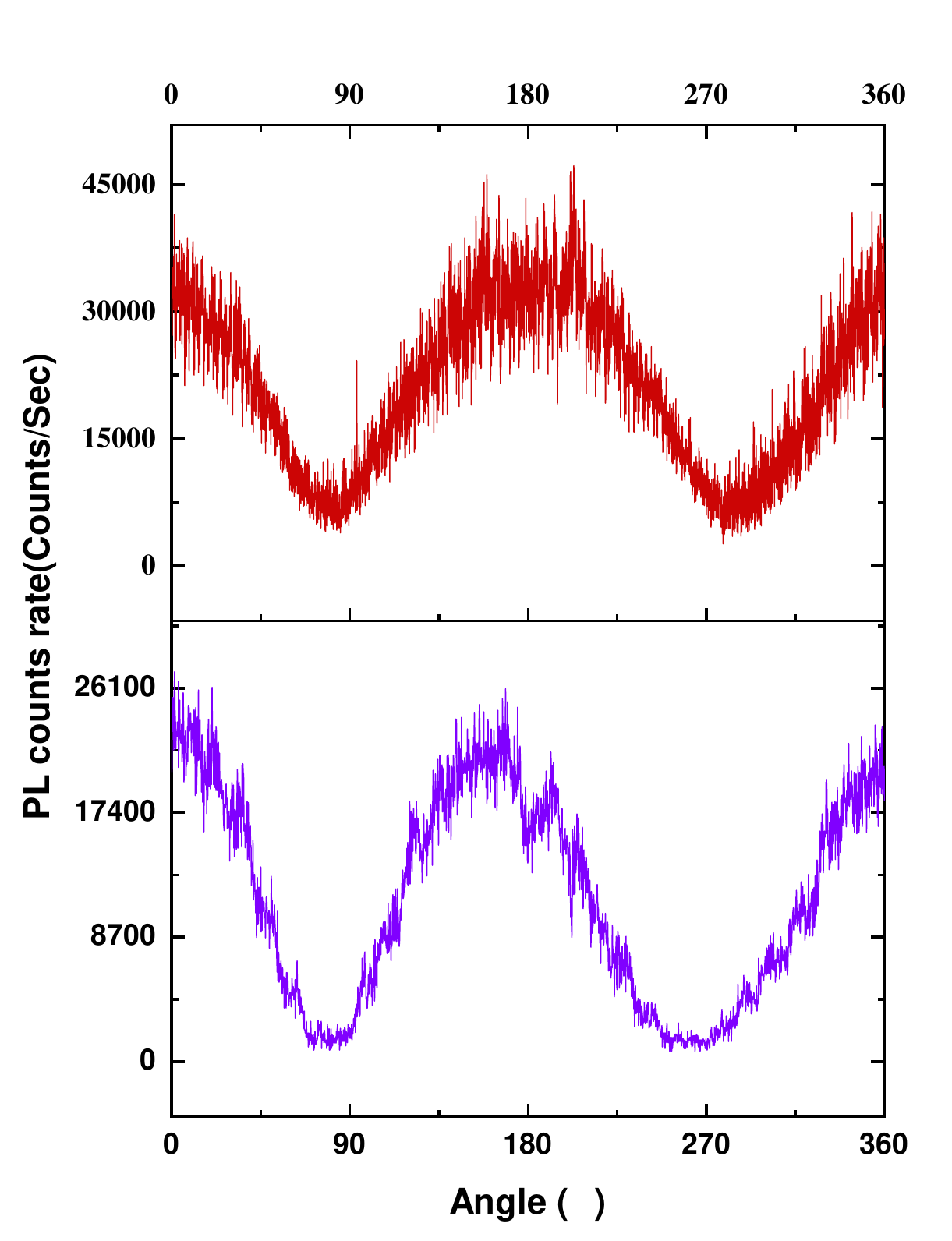}
\caption{PL counts rate as a function of the polarization angle of the excitation for two different spots.}
\label{polar}
\end{figure*}

Molecules on the hBN surface were excited using a linearly polarized laser. A half-wave plate placed in the excitation path was rotated to systematically vary the polarization angle of the incident beam while tracking the corresponding emission count rate. We observed a strong dependence of the PL intensity on polarization, as shown in Fig.~\ref{polar}.\\

\textbf{Lifetime Statistics}\\

\begin{figure*}[h!] 
\centering
\includegraphics[scale=0.95]{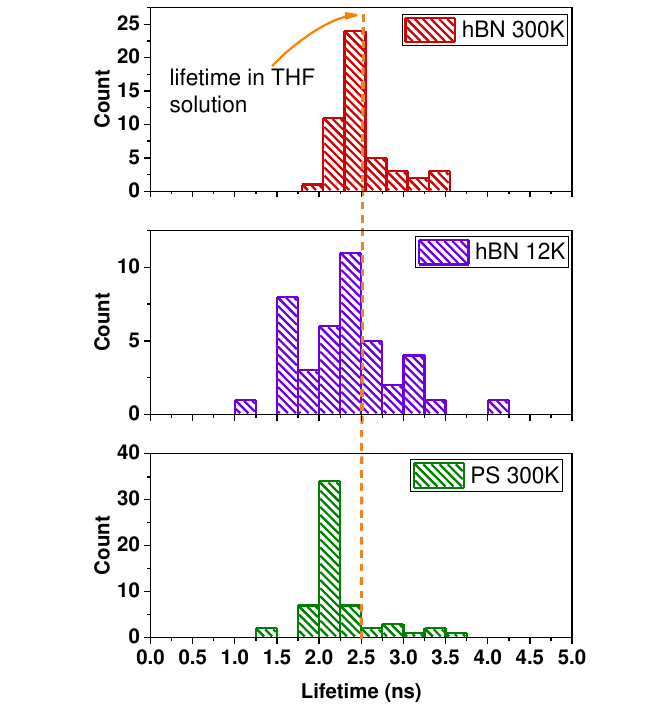}
\caption{ A statistical comparison of lifetime measured by TCSPC at room temperature on hBN, 12K on hBN and in PS matrix at 300K.}
\label{lifetime}
\end{figure*}

Fig.~\ref{lifetime} presents a statistical comparison of the excited-state lifetimes measured via TCSPC. This includes measurements taken on hBN at room temperature, on hBN at 12 K, in a PS matrix at 300 K, and in a THF solution. In the PS matrix, the average lifetime is approximately 2.2 ns, which is slightly shorter than that observed in the THF solution. This reduction is likely due to the difference in refractive index and to the introduction of non-radiative decay pathways within the solid-state matrix. On hBN at room temperature, the lifetimes are closer to the solution values but exhibit mild dispersion. In contrast, at low temperatures on the hBN, the measured lifetimes become highly dispersive.\\

%
%

\clearpage

\textbf{Higher-Density C$_{114}$tBu$_{10}$ on the hBN Surface at Low Temperature}\\

\begin{figure*}[h!] 
\centering
\includegraphics[width=0.6\linewidth]{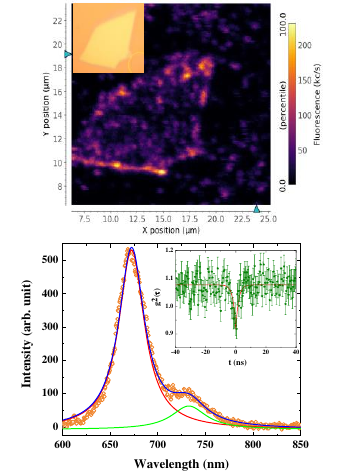}
\caption{ Top (inset): Optical micrograph of exfoliated hBN flake with single molecule deposition on surface. Confocal PL map of the molecules on hBN surface at room temperature for deposition of 5e-4 OD in THF. Bottom: A typical PL spectra on diffraction limited spots at 300K. Inset: Antibunching signature on the diffraction limited spot.}
\label{Higher_density}
\end{figure*}

Spin-coating a $5 \times 10^{-4}$ OD solution distributes the molecules as isolated, diffraction-limited spots across the hBN flakes shown in Fig.~\ref{Higher_density}. Although the room-temperature PL spectra of these spots appear characteristic of isolated monomers, second-order correlation measurements consistently yield $g^{(2)}(0)$ gross values above the 0.5 single-photon threshold. A representative $g^{(2)}(0)$ in Fig.~\ref{Higher_density} shows $g^{(2)}(0) \approx 0.9$, indicating that at this concentration, each diffraction-limited spot likely contains a small cluster of few molecules rather than an isolated single emitter.\\

\newpage

\textbf{Count rate distribution at low T}\\

\begin{figure*}[h!] 
\centering
\includegraphics[scale=0.55]{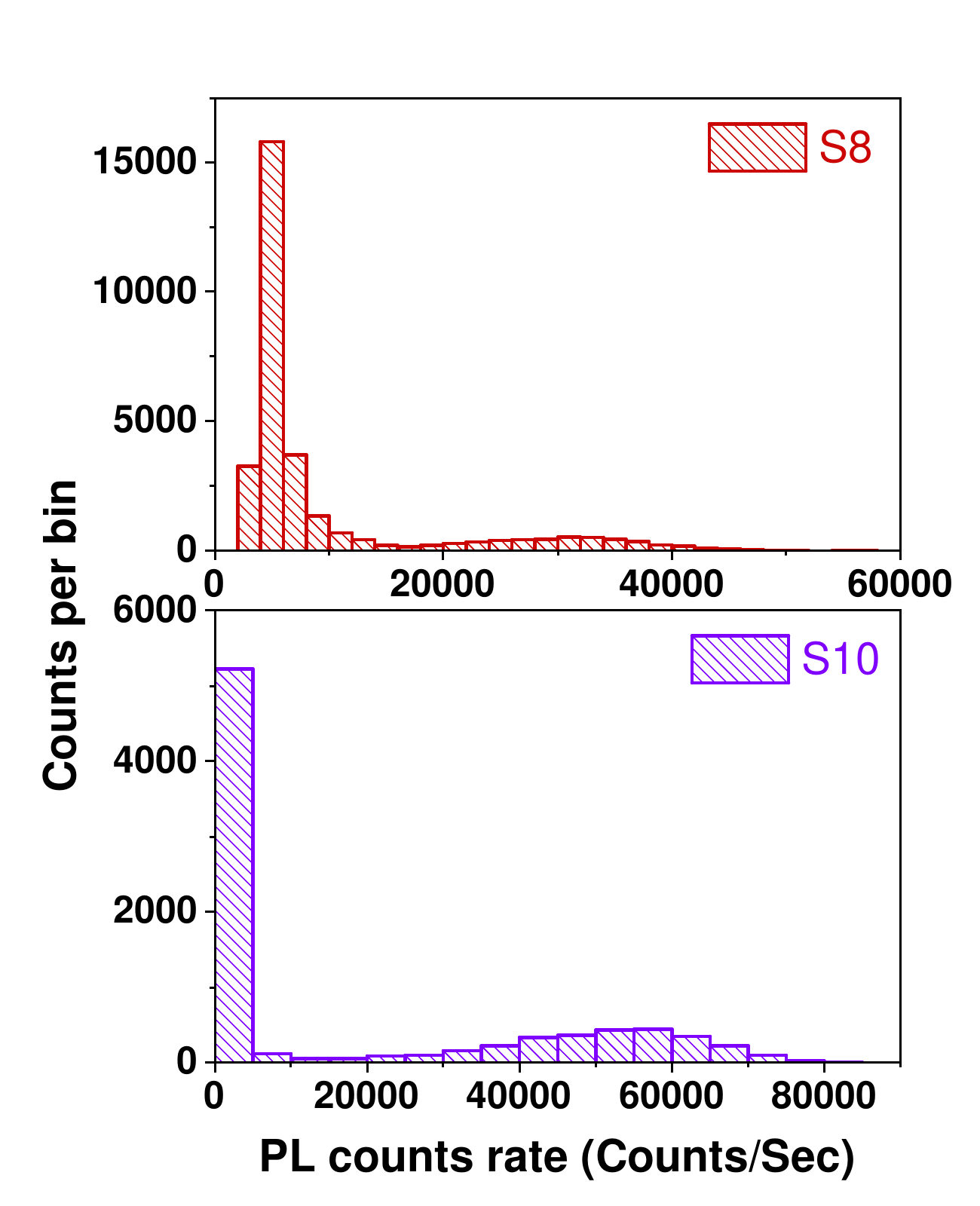}
\caption{Count rate distributions for spots S8 and S10 measured at 12K.}
\label{countrate_LowT}
\end{figure*}

\newpage

%

\begin{figure*}[h!] 
\centering
\includegraphics[scale=1]{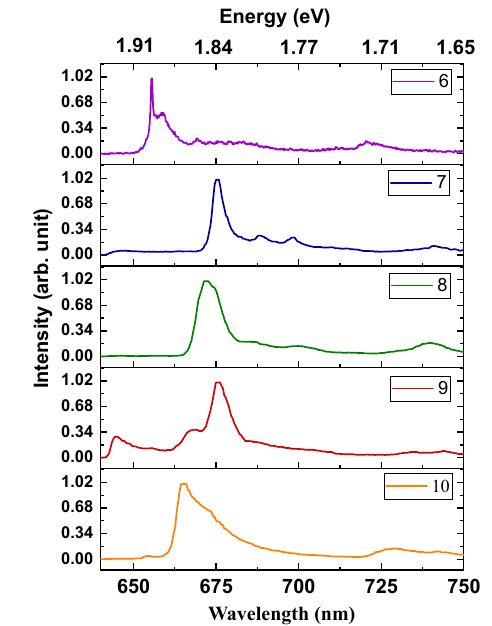}
\caption{Few large spectra of GQDs on hBN recorded at 12K.}
\label{largeGQD}
\end{figure*}

\textbf{Other type of GQD spectrum at cryogenic temperature}\\
The main paper presents a selection of GQDs with sharp spectra and diverse ZPL/VSB ratios. We also observed other kind of spectra that are not present during control experiments. Fig.~\ref{largeGQD} show few examples of such spectra. In most cases, the linewidth is large (dozen of meV). It is likely that these molecules are not directly in contact with the surface due to the presence of terraces or organic residues. Another explanation would be the presence of large and fast spectral diffusion that would be averaged on the timescale of the 30s acquisition time.

\end{document}